\documentclass[a4paper,11pt]{article}

\usepackage{booktabs}
\usepackage[T1]{fontenc}
\usepackage{lmodern}
\usepackage[utf8]{inputenc}
\usepackage{a4wide}
\usepackage{graphicx}
\usepackage{listings}
\usepackage{rotating}
\usepackage{tikz}
\usetikzlibrary{arrows.meta}
\usepackage{amsmath}
\usepackage{amsfonts}
\usepackage{amssymb}
\usepackage{url}
\usepackage[numbers]{natbib}
\usepackage{hyperref}

\newcommand{\tlaplus}{TLA\textsuperscript{+}}
\newcommand{\tablehead}[1]{{\small\sffamily\bfseries #1}}

\lstdefinestyle{tlaplus}{
  basicstyle=\small\ttfamily,
  columns=fullflexible,keepspaces=true,showstringspaces=false,
  morekeywords={MODULE,EXTENDS,VARIABLE,TRUE,FALSE,UNCHANGED,RECURSIVE,IF,THEN,ELSE,EXCEPT,DOMAIN,THEOREM,ASSUME,NEW,PROVE,BY,DEF},
  keywordstyle=\color{blue!60!black}\bfseries,
  morekeywords=[2]{Init,Next,Inv,Spec,Fairness,Prop,Liveness},
  keywordstyle=[2]\color{blue!60!black},
  morestring=[b]",
  stringstyle=\color{green!40!black},
  morecomment=[s]{(*}{*)},
  morecomment=[l]{\\*},
  commentstyle=\color{black!55},
  literate=
    {\\in}{{\textcolor{blue!60!black}{\textbackslash{}in}}}{3}
    {\\subseteq}{{\textcolor{blue!60!black}{\textbackslash{}subseteq}}}{9}
    {\\E}{{\textcolor{blue!60!black}{\textbackslash{}E}}}{2}
}

\title{Who Checks the Model Checkers:\\
       Hardened Testing of \tlaplus{} Tools\\[1ex]
  \Large Technical Report\footnote{Disclaimer: the text of this report is
    written by the report author.
    The AI tools were used to fix \LaTeX{} formatting, produce figures and
    tables from the project contents, and to find the bibliographical entries.}}
\author{Igor Konnov\thanks{This research was supported by a grant from the \tlaplus{} Foundation.}\\
  Independent Researcher, Vienna, Austria\\
  \href{mailto:igor@konnov.phd}{\texttt{igor@konnov.phd}}}
\date{November 2026}

\begin{document}

\maketitle

\begin{abstract}

    In 2026, frontier AI tools have adopted the \tlaplus{}
    trifecta~\cite{TLATrifecta2022} (TLC~\cite{TLC},
    Apalache~\cite{Apalache,ApalacheCAV2026}, and TLAPS~\cite{TLAPS}) for
    protocol verification, alongside Lean~4~\cite{demoura2021lean4}. As LLMs
    rely on the verdicts of model checkers and proof assistants to guide
    specification and verification, these formal verification tools must
    themselves be as free of bugs as possible.  Until recently, soundness and
    completeness issues in these tools were mostly found by human experts. A
    bug in a verification tool has two consequences: (1)~a false negative may
    misguide AI-driven proof search, and, more importantly, (2)~a false
    positive may give designers false confidence in a protocol, which an
    attacker's AI tool can exploit.

    We present FuzzTLA~\cite{FuzzTLA} --- a framework for systematic, hardened
    testing of the two \tlaplus{} model checkers, TLC and Apalache. Following
    differential testing, we run both checkers on generated inputs and
    cross-check their results; for features unsupported by Apalache, we compare
    single-worker TLC against multi-worker TLC. Test generation combines
    property-based, mutation, and metamorphic testing with random graph
    generation. Running the framework in August--December 2026, while building
    it, we found 110 issues, including 4 parsing bugs in SANY (one regression), 4
    defects causing incorrect verdicts in TLC (one a race condition), 17 in
    Apalache, 21 issues in Manyan (one causing incorrect verdicts), 2 issues in the Java overrides of the \tlaplus{} Community
    Modules~\cite{CommunityModules}, and 9 performance issues.

    This work would not have been feasible for a single researcher in several
    months without frontier AI tools. We report how we used Anthropic Claude
    Code, OpenAI Codex, and Moonshot Kimi to develop the framework and triage
    the findings.

\end{abstract}

\section{Introduction}

\tlaplus{} is the de-facto standard for specifying distributed
systems~\cite{lamport2002specifying}. The language and tools for
it~\cite{TLATrifecta2022} were used at Intel~\cite{Intel2003}, Amazon Web
Services~\cite{AWS2015}, Microsoft Research~\cite{CosmosDB2023,CCF2025},
Oracle~\cite{OracleBlog}, MongoDB~\cite{MongoDB2020,MongoDB2021}, to strengthen
the industrial designs of distributed systems. Further, \tlaplus{} tooling, in
particular, Apalache~\cite{Apalache,ApalacheCAV2026} was used to verify safety
of consensus algorithms and smart
contracts~\cite{Tendermint,Ethereum3SF,ChonkyBFT,AztecGovernance}. For further
case studies, we refer the reader to the page of the~\tlaplus{}
Foundation~\cite{TLAFoundationIndustry}. Most recently, the~\tlaplus{} tools
were used to produce machine-checked proofs with AI tools in
TLAPS-Bench~\cite{TLAPSBench2026}.

At the time of writing this technical report (November 2026), formal
verification tools are getting popular again\footnote{We use this term for both
proof assistants and model checkers: both take a formal specification and report
a verdict on its expected properties.}. We believe that this is caused by at
least three factors:

\begin{enumerate}

    \item AI tools are writing code at break-neck speed;
  
    \item Even though the quality of AI-generated code is increasing in general,
        the generated code often behaves different from the users' expectations;

    \item AI tools are getting better at writing formal specifications and
        formal proofs. 

\end{enumerate}

\paragraph{Bugs in FV tools.} Formal verification (FV) tools leave the AI tools
less room for cheating than the compilers for general programming languages. In
turn, this requires the verification tools to be as free of bugs as possible.
Among other tasks, AI tools are trained for finding cybersecurity issues, which
makes them excellent at cheating in formal proofs.

As any other software, formal verification tools have bugs, even though the
authors of the FV tools pay special attention to proving correctness of their
techniques (until recently, on paper, e.g., see~\cite{OtoniKKES23}), reviewing
the code, and eliminating soundness bugs. Proof assistants reduce trusted code
to a small kernel.  Lean 4 goes even further and implements its kernel in
several programming languages, including Lean.

Model checkers rarely come with machine-checkable proofs of their correctness,
CAVA~\cite{cava2013} and Veil~\cite{Veil2025,VeilWeb} being notable exceptions.
Veil is developed as part of the research programme on foundational multi-model
program verifiers~\cite{foundational2026}, and we encourage the readers to
experiment with Veil.

While we agree with the authors of Veil that their approach to developing model
checkers is intellectually superior to the state-of-the-art in industry, we do
not expect transition to Veil to happen overnight. This has to do with adoption:
\tlaplus{} has multiple tutorials, including online tutorials by Leslie Lamport,
several books, and internal onboarding material in companies. Experts
in~\tlaplus{} offer paid consulting services on how to write specifications and
efficiently check them (the author of this report included!). Further,
specification patterns in~\tlaplus{} were developed over years, and there is a
rich body of research papers on specification pitfalls. The \tlaplus{}
Foundation organizes several conferences every year, where the community members
present their success stories and tool improvements.

\paragraph{This project.} Until foundational FV tools such as Veil become
widespread, we have to improve the quality of the tools that people use in
practice every day. In this project, we develop FuzzTLA~\cite{FuzzTLA} --- a
framework for systematic, hardened testing of TLC and Apalache:

\begin{itemize}

    \item FuzzTLA builds upon a carefully crafted intermediate representation
        and type system of Apalache (Apalache IR).

    \item FuzzTLA follows the best practices of software fuzzers: (1)~The
        generated inputs are organized in a corpus, (2) a corpus is a single
        fuzzing campaign, (3)~all inputs are reproducible, (4)~a fuzzing
        campaign is set up in with a single configuration file.

    \item FuzzTLA accepts that there is no one superior approach to fuzzing.
        Hence, we combine property-based testing, mutation testing, metamorphic
        testing, and random-graph generation.

    \item FuzzTLA is built with LLM-assisted triage in mind. By programmatically
        filtering out known issues, we reduce the token costs when triaging new
        failures.

    \item FuzzTLA exports the corpus statistics to SQLite, thus, enabling other
      tools to analyze the campaign results and produce reports, including AI
      tools.

    \item FuzzTLA can be used as a conformance test suite for \emph{new} tools
	    for~\tlaplus{}. We have confirmed this hypothesis with
      Manyan~\cite{Manyan} (see the text below).

\end{itemize}

Another possibility to close the correctness gap in the model checkers
for~\tlaplus{} is by rewriting the model checkers in Lean~4, following the
foundational approach by the authors of Veil. As a co-author of Apalache, I
believe that this goal is very much within rich now. This goal does not
contradict the efforts of FuzzTLA. Rather, a rewriting effort would be
reinforced by FuzzTLA, as AI tools produce significantly fewer bugs, when they
are provided with a rich test suite. Of course, a model checker rewritten in
Lean \emph{must} come with a correctness proof. Otherwise, such an AI-generated
model checker becomes dangerous slop that gives its users false confidence.
Unfortunately, AI tools are also good at producing plausibly-looking code in
Lean, which, obviously, does not become automatically correct.

\paragraph{TLC.} Until recently, the main working horse of the~\tlaplus{}
community was the explicit-state model checker~TLC. This model checker
enumerates all reachable states of a~\tlaplus{} specification for the fixed
values of its parameters. When the specification may produce infinitely many
states, the users have to constrain the tool's search space.

TLC is so popular in the community that some of its prominent users use the
names TLC and~\tlaplus{} interchangeably. It is a mature tool that was
peer-reviewed by many of its developers and users over 27 years of the tool
development. Further, TLC was systematically tested with the Validation Test
Suite~\cite{ValidationTestSuite} that was designed for qualification in the
automotive industry at NVIDIA. Hence, we expected the chances of finding serious
issues in TLC to be low. In general, TLC held to this expectation. We found only
four defects causing incorrect verdicts, one of them being found shortly
before we found it.

\paragraph{Apalache.} Started as a research project in 2016, Apalache is
much younger than TLC. It is a symbolic model checker for~\tlaplus{}. The main
job of Apalache is to encode all behaviors of a \tlaplus{} specification as
constraints of the SMT solvers Z3~\cite{Z3} and CVC~5~\cite{CVC5}. Since the
logic of~\tlaplus{} is much richer than the standard SMT theories, Apalache
solves a bounded model checking problem with SMT: (1)~It explores specification
behaviors up to a given length, and (2)~it bounds the sizes of all data
structures. As a result, Apalache produces only \emph{quantifier-free} encodings
in SMT. In our experience, quantifier-free encodings scale better to large
verification problems than the smarter SMT theories with quantifiers.

As Apalache received less reviewers' attention, we expected it to have more
bugs, and we were not disappointed. FuzzTLA has found 17 defects causing incorrect
verdicts in the encodings, temporal checking, constant simplification, and module
rewiring. In addition to that, it is well-known that Apalache
(as well as TLAPS) cannot produce runtime errors, as TLC does when it detect
invalid function application or \texttt{CHOOSE} being applied to an empty set.
We classified such differences in behavior of TLC and Apalache as conformance
mismatches.

\paragraph{TLAPS.} TLAPS is a proof system for~\tlaplus{}. It uses multiple
prover backends and SMT solvers to verify proofs that are written with
the~\tlaplus{} proof language. Though both Apalache and TLAPS use SMT as
backends, they do it differently. TLAPS runs SMT solvers to prove relatively
small sets of constraints, which are written with quantified theories. In
contrast, Apalache constructs large sets of constraints, but using simpler
theories. We did not try to fuzz TLAPS with FuzzTLA. However, we used it as a
third oracle, when it was not clear to us which model checker was wrong.
Further, we generated proofs of correctness for metamorphic transformations.

\paragraph{Overview of the findings.}
Running FuzzTLA in August--December 2026, while developing the framework, we
found 110 issues, summarized in Table~\ref{tab:findings}. These include four
parsing bugs in SANY (one regression), four defects causing incorrect verdicts
in TLC (one a race condition), 17 in Apalache, 21 issues in Manyan (one causing
incorrect verdicts), two in the
Java overrides of the \tlaplus{} Community Modules, and nine performance
issues. The categories overlap in this enumeration: the performance issues
are included in the totals for the individual tools. Incorrect verdicts range
from spurious counterexamples to missed violations; other findings concern
crashes, rejection of valid inputs, inconsistent error codes, and resource
consumption. Several defects appear on specifications with only one reachable
state, so their cause is expression evaluation or property translation rather
than state-space exploration. Section~\ref{sec:selected-findings} presents
selected cases, including empty function sets and incorrect temporal reasoning.

We have also added support for alternative model checkers. We ran three
campaigns comparing TLC with Manyan~\cite{Manyan}, a new explicit-state model
checker written in C11. The 21 Manyan findings include parser and evaluation
defects, a use-after-free crash, one defect causing incorrect verdicts, and two
performance issues. The first 14 findings were fixed in Manyan~0.18.0.
Campaigns~94 and~95 against Manyan~0.19.1 added seven findings. Five, including
the incorrect-verdict defect, were fixed in Manyan~0.20.3; two still reproduce
in that release.\footnote{\href{https://github.com/tlaplus/model-checker-hardening/tree/main/findings/manyan}{Manyan
findings}. Initial affected version: \texttt{a9ca4f38}; fixed release:
\texttt{5522fa6b}. FuzzTLA \texttt{f8e3696a}, \texttt{390ea420}, and
\texttt{fa5b6c03}; reference TLC \texttt{7e64fd0} and \texttt{bc1b506}.
Later campaigns: FuzzTLA \texttt{eac7b85c} and \texttt{669da5c0},
Manyan \texttt{5a9b46a2}, reference TLC \texttt{40a7882}; fixes checked in
Manyan~0.20.3 (\texttt{11aa630f}). Apalache was not involved.}

\begin{table}[t]
  \centering
  \caption{Findings by tool and category. \emph{Community Modules} stands for
  the TLC overrides (Java implementations) of the \tlaplus{} Community
  Modules~\cite{CommunityModules}. Counts include open and closed findings
  in the catalog as of December 2, 2026. Incorrect verdicts include missed
  violations, spurious counterexamples, and inconsistent verdicts for equivalent specifications;
  counts refer to defects, not individual verdicts.}
  \label{tab:findings}
  \begin{tabular}{lrrrrr}
    \toprule
    \tablehead{Tool} & \tablehead{Total}
      & \tablehead{\shortstack{Incorrect\\verdicts}} & \tablehead{Performance}
      & \tablehead{Error codes} & \tablehead{Other} \\
    \midrule
    Apalache          & 57 & 17 & 4 &  1 & 35 \\
    TLC               & 26 &  4 & 3 & 11 &  8 \\
    Community Modules &  2 &  0 & 0 &  0 &  2 \\
    SANY              &  4 &  0 & 0 &  0 &  4 \\
    Manyan            & 21 &  1 & 2 &  2 & 16 \\
    \midrule
    \textbf{Total}    & \textbf{110} & \textbf{22} & \textbf{9} & \textbf{14} & \textbf{65} \\
    \bottomrule
  \end{tabular}
\end{table}

\section{Tool architecture}

FuzzTLA combines several ideas from property-based testing and fuzzing.
Conceptually, our tool has the features of a black box, type-directed,
structure-aware fuzzer.

From the project start, we have decided to pay special attention to the tool
architecture. Since the actual code was generated by AI tools and reviewed by
the author of this report, we had to establish clear architectural boundaries
for the AI tools. The particular technical decisions are documented
in~\cite{FuzzTLAArchitectureDecisions}. These documents are mainly read by the
LLMs to avoid design drifts. Most importantly, we have made two crucial
decisions about the overall design of the tool:

\begin{itemize}

  \item \textbf{Corpus design~\cite{FuzzTLAWorkflows}.} Our approach to
    campaign and corpus organization is inspired by AFL~\cite{AFL} and
    CargoFuzz~\cite{CargoFuzz}.  Since the main goal of FuzzTLA is to find
    differential errors, apart from trying to crash the~\tlaplus{} parser, we
    extended the approach from simply storing the inputs in a directory to a
    pipeline: The inputs are generated and then moved between various stages.

  \item \textbf{IR generators~\cite{FuzzTLAIRGenerators}.} When it comes to
    input generation, we borrowed the ideas from property-based testing.  In
    particular, we generate byte arrays and decode them in the spirit of
    Hypothesis~\cite{HypothesisReducer2020}. In contrast to Hypothesis, we do
    not fit our input encoding to better support shrinking, but we fit it to
    byte-level mutations.

\end{itemize}

In the following two sections, we present these two design decisions in more
detail.

\subsection{Fuzzing campaign and corpus design}\label{sec:pipeline}

Following AFL and CargoFuzz, we organize a fuzzing campaign around a single
corpus directory. A campaign is initialized with the command:

\begin{verbatim}
./bin/fuzztla init --corpus=<dir> --how=<technique> [parameters]
\end{verbatim}

This command populates the corpus directory with the initial files and
directory. Most importantly, it produces the default configuration file called
\texttt{config.toml}, which is used to fine-tune the campaign.  The
initialization command also records the random seeds and snapshots the tool
libraries, for reproducibility.

Once the campaign has been configured, the user has to simply run it:

\begin{verbatim}
./bin/fuzztla run --corpus=<dir> [--continue]
\end{verbatim}

Since fuzzing campaigns may take hours and days, we expect FuzzTLA to crash.
For instance, an automatic nightly update of Java crashed our experiments
several times. Our design naturally supports this, as corpus inputs are simply
files.

\begin{sidewaysfigure}[p]
  \centering
\begin{tikzpicture}[
  x=.97cm,y=1cm,
  font=\fontsize{9}{11}\selectfont,
  stage/.style={draw=black!55,fill=blue!4,rounded corners=3pt,line width=.6pt},
  dir/.style={draw=black!45,fill=white,rounded corners=1pt,
    minimum height=4.4mm,inner sep=2pt,font=\fontsize{9}{11}\selectfont\ttfamily},
  heading/.style={font=\small\bfseries},
  flow/.style={-{Stealth[length=1.7mm]},line width=.65pt,draw=black!80},
  wire/.style={line width=.65pt,draw=black!80},
  optional/.style={dashed},
  proposed/.style={densely dotted},
  crash/.style={draw=red!65!black},
  feedback/.style={draw=blue!65!black},
  dot/.style={circle,fill=black!80,inner sep=1.2pt}
]
\draw[stage] (0,-4.7) rectangle (3.4,-6.7);
\node[heading] at (1.7,-5.05) {Generated inputs};
\node[dir,minimum width=3cm] (inp) at (1.7,-5.65) {00-inputs};
\node[dir,minimum width=3cm] at (1.7,-6.25) {00-known-defects};
\draw[stage] (4.1,-4.7) rectangle (7.5,-7.3);
\node[heading] at (5.8,-5.05) {Parser};
\node[dir,minimum width=3cm] (pp) at (5.8,-5.65) {01parser-pass};
\node[dir,minimum width=3cm] at (5.8,-6.25) {01parser-fail};
\node[dir,minimum width=3cm] (pc) at (5.8,-6.85) {01parser-crash};
\draw[flow] (inp.east) -- (4.1,-5.65);

\foreach \id/\prefix/\title/\top in {
  apa/02apa/Apalache/-1.2,
  tlc/02tlc/TLC/-4.65,
  tlcn/02tlcn/{TLC-n (optional)}/-8.1} {
  \draw[stage] (8.15,\top) rectangle (13,\top-3.2);
  \node[heading] at (10.75,\top-.3) {\title};
  \node[dir,minimum width=4.15cm] (\id-in) at (10.75,\top-.8) {\prefix-inputs};
  \node[dir,minimum width=4.15cm] (\id-pass) at (10.75,\top-1.4) {\prefix-pass};
  \node[dir,minimum width=4.15cm] (\id-ce) at (10.75,\top-1.9) {\prefix-counterexample};
  \node[dir,minimum width=4.15cm] (\id-fail) at (10.75,\top-2.4) {\prefix-fail};
  \node[dir,minimum width=4.15cm] (\id-crash) at (10.75,\top-2.9) {\prefix-crash};
  \draw[wire] (\id-in.west) -- (8.3,\top-.8) -- (8.3,\top-2.9);
  \foreach \out in {pass,ce,fail,crash}
    \draw[flow] (8.3,\top-.8 |- \id-\out.west) -- (\id-\out.west);
  \foreach \out in {pass,ce,fail}
    \draw[wire] (\id-\out.east) -- (13.3,\top-.8 |- \id-\out.east);
  \draw[wire] (13.3,\top-1.4) -- (13.3,\top-2.4);
  \node[dot] at (13.3,\top-1.9) {};
  \draw[wire,crash] (\id-crash.east) -- (13.7,\top-2.9);
  \node[dot,fill=red!65!black] at (13.7,\top-2.9) {};
}
\draw[wire] (pp.east) -- (8,-5.65) -- (8,-2);
\draw[flow] (8,-2) -- (apa-in.west);
\draw[flow] (8,-5.45) -- (tlc-in.west);
\node[dot] at (8,-5.45) {};
\draw[flow,optional] (8,-5.65) -- (8,-8.9) -- (tlcn-in.west);
\draw[wire] (13.3,-3.1) -- (13.3,-10);

\draw[stage] (14.4,-4.7) rectangle (17.9,-6.7);
\node[heading] at (16.15,-5.05) {Aggregator};
\node[dir,minimum width=3.1cm] (ap) at (16.15,-5.65) {03aggregator-pass};
\node[dir,minimum width=3.1cm] (af) at (16.15,-6.25) {03aggregator-fail};
\draw[flow] (13.3,-5.45) -- (14.4,-5.45);
\node[dot] at (13.3,-5.45) {};
\draw[stage] (18.7,-4.7) rectangle (22.2,-6.7);
\node[heading] at (20.45,-5.05) {Quality gate};
\node[dir,minimum width=3.1cm] (qp) at (20.45,-5.65) {04quality-pass};
\node[dir,minimum width=3.1cm] at (20.45,-6.25) {04quality-fail};
\draw[flow] (ap.east) -- (18.7,-5.65);

\draw[stage] (15.1,-1.2) rectangle (22.2,-2.6);
\node[heading] at (18.65,-1.6) {Mutator};
\node at (18.65,-2.15) {Input-stage candidate source};
\draw[flow,feedback] (qp.east) -- (22.6,-5.65) -- (22.6,-1.9) -- (22.2,-1.9);
\draw[flow,feedback] (18.65,-1.2) -- (18.65,-.35) -- (-.35,-.35)
  -- (-.35,-5.65) -- (inp.west);
\node[fill=white,text=blue!65!black] at (7.3,-.35) {Mutated candidates};

\draw[stage,densely dotted,fill=black!2] (14.4,-8.1) rectangle (22.2,-11.3);
\node[heading,align=center] at (16.2,-9.1) {Final test suite\\(proposed)};
\node[dir,minimum width=3.2cm] (tp) at (20.2,-8.9) {99tests-pass};
\node[dir,minimum width=3.2cm] (tf) at (20.2,-9.8) {99tests-fail};
\node[dir,minimum width=3.2cm] (tc) at (20.2,-10.7) {99tests-crash};
\node[dot,fill=blue!65!black] at (22.6,-5.65) {};
\draw[flow,proposed] (22.6,-5.65) -- (22.6,-7.4) -- (20.2,-7.4) -- (tp.north);
\draw[flow,proposed] (af.south) -- (16.15,-7.7) -- (18.2,-7.7) -- (18.2,-9.8) -- (tf.west);
\draw[wire,crash] (13.7,-4.1) -- (13.7,-11.8);
\draw[wire,crash] (pc.south) -- (5.8,-11.8) -- (13.7,-11.8);
\node[dot,fill=red!65!black] at (13.7,-11.8) {};
\draw[flow,crash,proposed] (13.7,-11.8) -- (20.2,-11.8) -- (tc.south);
\node[fill=white,text=red!65!black] at (10.5,-11.8) {Parser crash};
\node[anchor=west,text=red!65!black] at (14.4,-12.2) {Parser and checker crashes bypass aggregation};
\end{tikzpicture}
   \caption{FuzzTLA architecture, adapted from the
    workflow diagram~\cite{FuzzTLAWorkflows}.
    Outer boxes denote pipeline components; inner boxes name corpus directories.
    The mutator supplies candidates to the input stage and owns no directory.
    Dashed arrows mark the optional TLC-n branch; dotted arrows lead to the
    proposed final test suites. Junction dots indicate joined paths.}
  \label{fig:tool-architecture}
\end{sidewaysfigure}
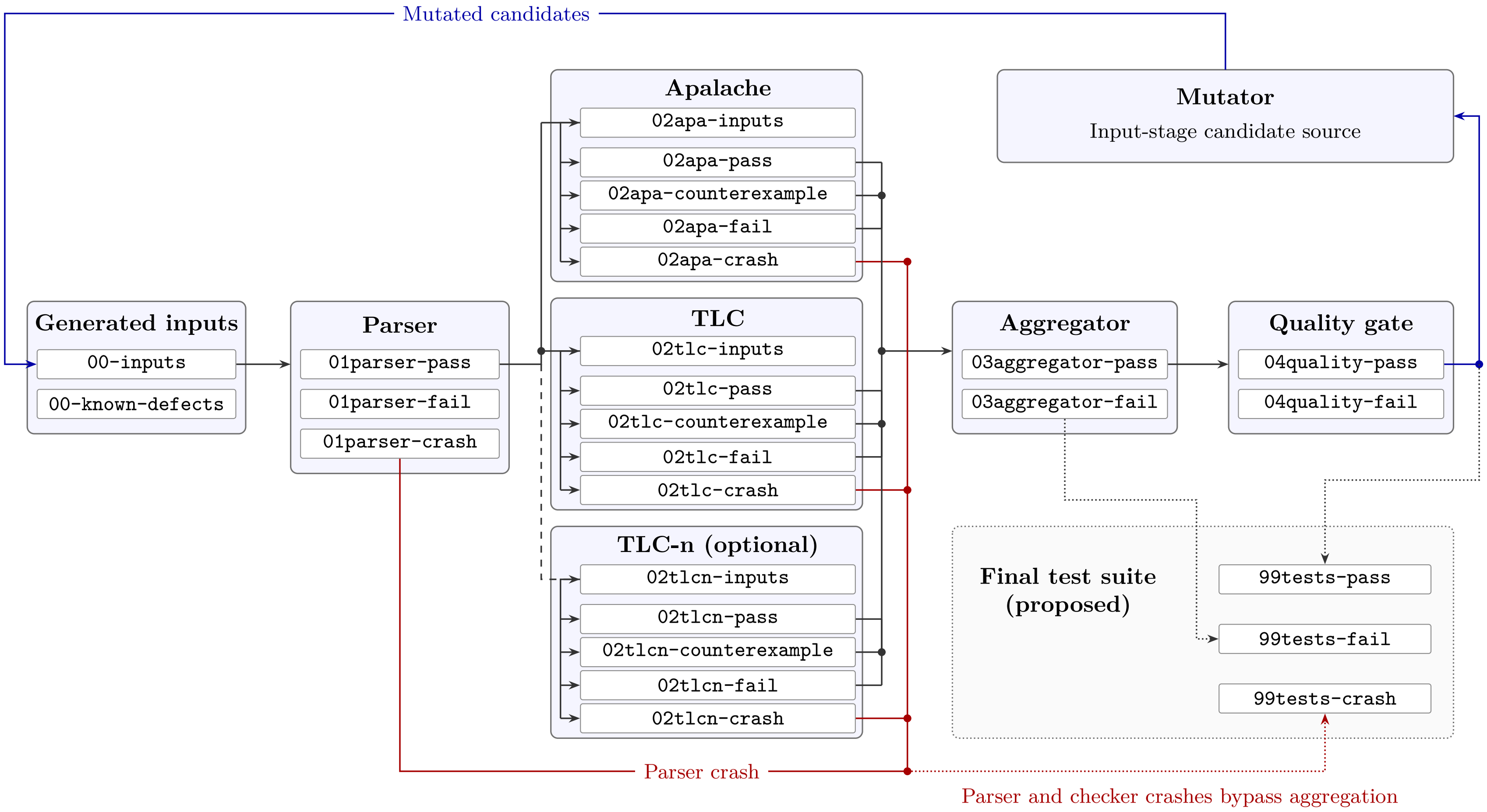

Figure~\ref{fig:tool-architecture} shows the processing pipeline and the corpus
directories that record each input's status. Successfully parsed inputs are
checked in parallel, and the aggregator compares the non-crash verdicts.  The
quality gate selects inputs according to several quality criteria. High-quality
inputs go into the final test suite, which can be handed-over to engineers as a
conformance test suite. Further, high-quality inputs may pass to an optional
mutator that produces new inputs. In contrast to completely random input
generation like in property-based testing, this way, we improve input
generation with a feedback loop.

While the classical fuzzers like AFL accumulate the exact inputs of the program
under test, our corpus entries are annotated. They carry the details of how the
entries were generated and how they were processed with the various stages of
the pipeline. An example of such an entry is shown in
Figure~\ref{fig:corpus-entry-example}. Since FuzzTLA can produce millions on
entries, it is crucial to save on the disk space. This is why the corpus
entries are stored in the binary CBOR format.

\begin{figure}[!htb]
  \centering
\begingroup
\definecolor{cborkey}{RGB}{45,80,150}
\definecolor{cborstring}{RGB}{0,105,80}
\definecolor{cbornumber}{RGB}{150,75,0}
\newcommand{\cborfield}[1]{\textcolor{cborkey}{\textbf{"#1"}}}
\begin{minipage}{.96\linewidth}
\lstset{
  basicstyle=\small\ttfamily,
  columns=fullflexible,keepspaces=true,showstringspaces=false,
  frame=single,framesep=3mm,rulecolor=\color{black!40},
  backgroundcolor=\color{black!2},
  morestring=[b]",stringstyle=\color{cborstring},
  moredelim=[s][\color{black!55}\itshape]{<}{>},
  literate=
    {"kind"}{{\cborfield{kind}}}{6}
    {"input"}{{\cborfield{input}}}{7}
    {"gen"}{{\cborfield{gen}}}{5}
    {"generation"}{{\cborfield{generation}}}{12}
    {"cohort"}{{\cborfield{cohort}}}{8}
    {"richness"}{{\cborfield{richness}}}{10}
    {"stages"}{{\cborfield{stages}}}{8}
    {"parser"}{{\cborfield{parser}}}{8}
    {"tlc"}{{\cborfield{tlc}}}{5}
    {"apalache"}{{\cborfield{apalache}}}{10}
    {"aggregator"}{{\cborfield{aggregator}}}{12}
    {"verdict"}{{\cborfield{verdict}}}{9}
    {"startTime"}{{\cborfield{startTime}}}{11}
    {"endTime"}{{\cborfield{endTime}}}{9}
    {"metrics"}{{\cborfield{metrics}}}{9}
    {"phase"}{{\cborfield{phase}}}{7}
    {"distinctStates"}{{\cborfield{distinctStates}}}{16}
    {0}{{\textcolor{cbornumber}{0}}}{1}
    {1}{{\textcolor{cbornumber}{1}}}{1}
    {2}{{\textcolor{cbornumber}{2}}}{1}
    {3}{{\textcolor{cbornumber}{3}}}{1}
    {4}{{\textcolor{cbornumber}{4}}}{1}
    {5}{{\textcolor{cbornumber}{5}}}{1}
    {6}{{\textcolor{cbornumber}{6}}}{1}
    {7}{{\textcolor{cbornumber}{7}}}{1}
    {8}{{\textcolor{cbornumber}{8}}}{1}
    {9}{{\textcolor{cbornumber}{9}}}{1}
}
\begin{lstlisting}
{
  "kind": "module",
  "input": <generator byte string for the enclosing module>,
  "gen": {
    "generation": 0,
    "cohort": 2,
    "richness": 3.0
  },
  "stages": {
    "parser": {
      "verdict": "pass",
      "startTime": 1(1794909600), "endTime": 1(1794909601)
    },
    "tlc": {
      "verdict": "pass",
      "startTime": 1(1794909601), "endTime": 1(1794909603),
      "metrics": { "phase": "complete", "distinctStates": 4 }
    },
    "apalache": {
      "verdict": "pass",
      "startTime": 1(1794909601), "endTime": 1(1794909605)
    },
    "aggregator": {
      "verdict": "pass",
      "startTime": 1(1794909605), "endTime": 1(1794909605)
    }
  }
}
\end{lstlisting}
\end{minipage}
\endgroup
   \caption{An example of a CBOR entry \texttt{03aggregator-pass/<sha256>.cbor}.
    This entry passed Parser, TLC, Apalache, and Aggregator.
  }
  \label{fig:corpus-entry-example}
\end{figure}

The command \texttt{fuzztla print} decodes a corpus entry into readable
\tlaplus{}. For example, the following command prints a small module with
sets and an existential quantifier from a PBT campaign.
The \texttt{--corpus} option selects the campaign's generator
settings, which are needed to reproduce the original module.

\begin{lstlisting}[basicstyle=\small\ttfamily,columns=fullflexible,keepspaces=true]
  ./bin/fuzztla print --corpus corpusNNN corpusNNN/04quality-pass/<entry>.cbor
\end{lstlisting}

Figure~\ref{fig:printed-module-example} shows the output module.

\begin{figure}[tp]
\begin{lstlisting}[style=tlaplus]
-------------------- MODULE FuzzInput --------------------
EXTENDS Integers, Sequences, FiniteSets, TLC, Apalache, Variants

VARIABLE (* @type: Bool; *) var0
VARIABLE (* @type: Bool; *) var1
VARIABLE (* @type: Int; *) step

(* @type: ((Seq(Str)) => Bool); *)
Op3(parameter2) == FALSE
(* @type: (() => Bool); *)
Act5 == var0' \in { TRUE, FALSE }

(* @type: (() => Bool); *)
Init ==
  var0 \in { FALSE, FALSE, FALSE, FALSE, FALSE, FALSE }
    /\ var1 = FALSE
    /\ step = 0

(* @type: (() => Bool); *)
Next ==
  ((step < 5
        /\ ((var1' = ({ "1", "2", "3" } \subseteq { "1", "2", "3" })
            /\ UNCHANGED var0)
          \/ (var0' = var1 /\ UNCHANGED var1))
        /\ step' = step + 1))
    \/ UNCHANGED (<<var0, var1, step>>)

(* @type: (() => Bool); *)
Inv == var1 \/ (\E q4 \in { TRUE, FALSE }: q4)

(* @type: (() => Bool); *)
Fairness == TRUE
(* @type: (() => Bool); *)
Spec == Init /\ []([Next]_(<<var0, var1, step>>)) /\ Fairness
(* @type: (() => Bool); *)
Prop == TRUE
(* @type: (() => Bool); *)
Liveness == Fairness => Prop
==========================================================
\end{lstlisting}
  \caption{A complete generated \tlaplus{} module printed by
    \texttt{fuzztla print}, with type annotations retained and layout compacted.}
  \label{fig:printed-module-example}
\end{figure}

\subsection{IR Generators}\label{sec:ir-generators}

Our goal is to produce~\tlaplus{} specifications of reasonable shapes.
Otherwise, the~\tlaplus{} parser SANY would simply reject them. Testing
robustness of SANY is a secondary goal in this project. Typically, such
structure-aware fuzzing is done by following a language grammar. However,
the~\tlaplus{} grammar is well-known to be hard to work with. Hence, we have
decided to work at the level of an intermediate representation of~\tlaplus{}.

Since the author of this report co-authored Apalache, the most obvious design
choice was to use the Apalache IR. Luckily, the Apalache team have invested
their time in defining a robust typed intermediate representation. Moreover,
Jure Kukovec wrote a type-checking builder for this IR. As a result, it
required us little effort to plug in Apalache IR into the project. The only
difficulty was code ergonomics: Apalache IR and its builders are written in
Scala and compile to JVM bytecode. This bytecode exposes internals of the Scala
code such as singletons. To make the builder API look Java-native, we have
defined a Java facade in Apalache.

When it came to writing IR generators, our initial plan was to write them with
one of the PBT libraries such as JQWIK~\cite{Jqwik}, or Hegel~\cite{HegelJava}.
Right before our project started, JQWIK declared their Anti-AI Usage
Clause~\cite{JqwikAntiAI}. To avoid further risks with external libraries, we
have decided to design our own simple generation framework. This was a good
decision, as we had to change the decoding algorithm several times. As we
found, AI tools became good at writing custom generators, so the value of PBT
libraries is not obvious to us.

We explain the idea of the IR generators with examples. For a detailed write-up
on the generators' design, check the architecture
document~\cite{FuzzTLAIRGenerators}. We start with~\tlaplus{} expressions.
Given a byte array, an expression generator does two things: (1)~It decodes the
expected type of the expression from the array prefix, and (2)~It decodes the
expression structure by \emph{following the type structure} and constructs the
resulting expression in the intermediate representation. Our generators fall
back to terminal expressions when the input is exhausted or generation limits
are reached, avoiding rejection merely because an input is too short. Some
decoded choices can still lead to rejection. For instance, we may produce an
expression of an operator type, which is not a valid expression in~\tlaplus{}.

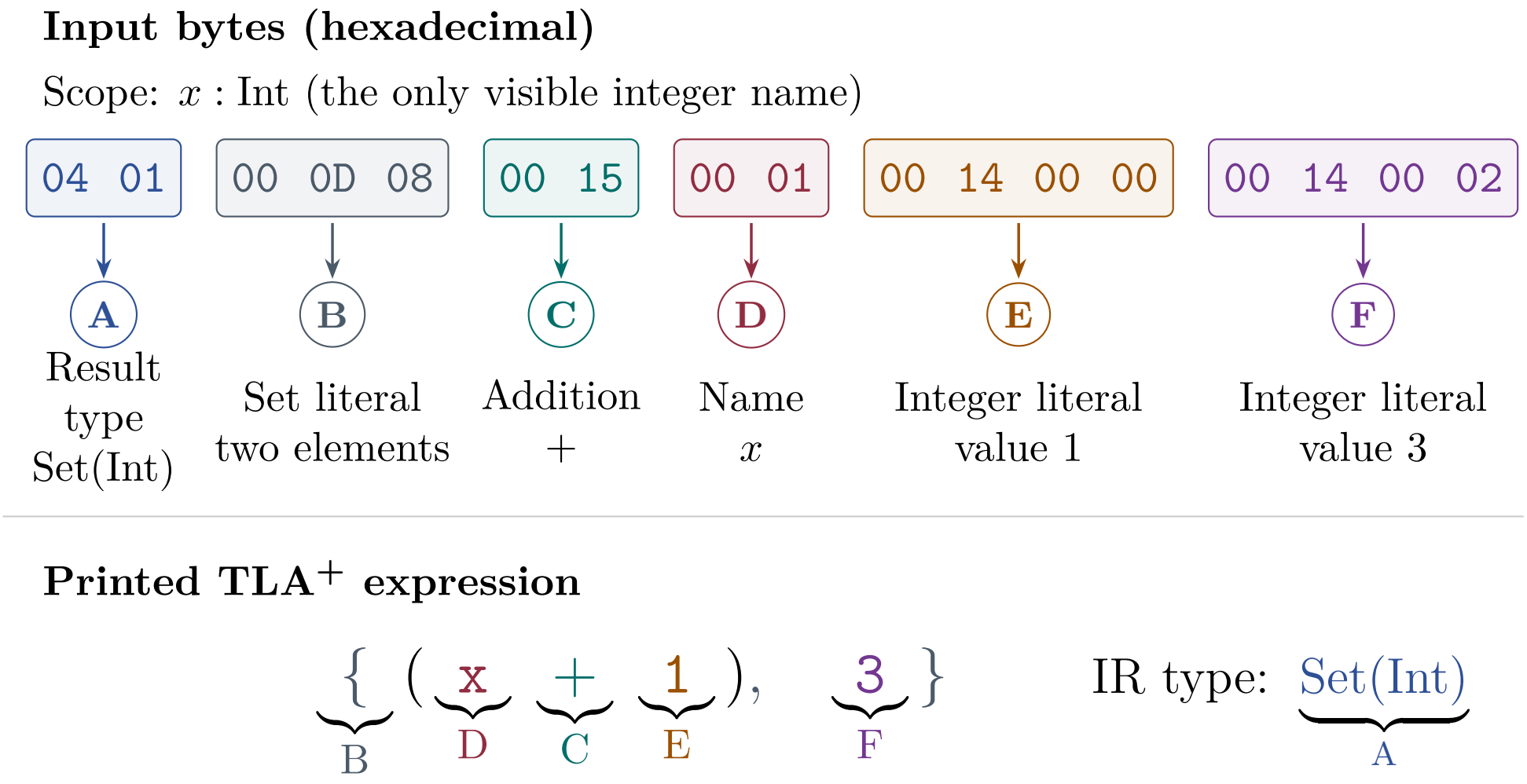
\begin{figure}
  \centering
\begingroup
\definecolor{irtype}{RGB}{45,80,150}
\definecolor{irset}{RGB}{75,90,105}
\definecolor{irplus}{RGB}{0,110,105}
\definecolor{irname}{RGB}{145,45,65}
\definecolor{irleft}{RGB}{155,80,0}
\definecolor{irright}{RGB}{115,55,145}
\begin{tikzpicture}[
  x=1cm,y=1cm,
  font=\small,
  byte/.style={minimum width=.65cm,minimum height=.65cm,
    inner sep=0pt,font=\ttfamily\normalsize},
  choice/.style={align=center,font=\small,inner sep=0pt},
  marker/.style={circle,draw,inner sep=2pt,font=\footnotesize\bfseries},
  flow/.style={-{Stealth[length=1.7mm]},line width=.65pt}
]
\node[anchor=west,font=\small\bfseries] at (0,1.25) {Input bytes (hexadecimal)};
\node[anchor=west] at (0,.7) {Scope: $x:\mathrm{Int}$ (the only visible integer name)};
\foreach \start/\count/\shade in {
  0/2/irtype,1.6/3/irset,3.85/2/irplus,5.45/2/irname,
  7.05/4/irleft,9.95/4/irright} {
  \draw[draw=\shade,fill=\shade!7,rounded corners=2pt]
    (\start,-.325) rectangle (\start+\count*.65,.325);
}
\foreach \pos/\value/\shade in {
  .325/04/irtype,.975/01/irtype,
  1.925/00/irset,2.575/0D/irset,3.225/08/irset,
  4.175/00/irplus,4.825/15/irplus,
  5.775/00/irname,6.425/01/irname,
  7.375/00/irleft,8.025/14/irleft,8.675/00/irleft,9.325/00/irleft,
  10.275/00/irright,10.925/14/irright,11.575/00/irright,12.225/02/irright}
  \node[byte,text=\shade] at (\pos,0) {\value};

\foreach \pos/\letter/\shade in {
  .65/A/irtype,2.575/B/irset,4.5/C/irplus,6.1/D/irname,
  8.35/E/irleft,11.25/F/irright} {
  \draw[flow,draw=\shade] (\pos,-.38) -- (\pos,-.85);
  \node[marker,text=\shade,draw=\shade] at (\pos,-1.15) {\letter};
}
\node[choice,text width=1.6cm] at (.65,-2.05)
  {Result type\\$\mathrm{Set(Int)}$};
\node[choice,text width=2.1cm] at (2.575,-2.05)
  {Set literal\\two elements};
\node[choice,text width=1.6cm] at (4.5,-2.05)
  {Addition\\$+$};
\node[choice,text width=1.4cm] at (6.1,-2.05)
  {Name\\$x$};
\node[choice,text width=2.6cm] at (8.35,-2.05)
  {Integer literal\\value $1$};
\node[choice,text width=2.6cm] at (11.25,-2.05)
  {Integer literal\\value $3$};

\draw[black!20] (-.2,-2.85) -- (12.6,-2.85);
\node[anchor=west,font=\small\bfseries] at (0,-3.4) {Printed \tlaplus{} expression};
\node[font=\Large] at (5.1,-4.5) {
  $\underbrace{\textcolor{irset}{\mathtt{\{}}}_{\textcolor{irset}{\mathrm{B}}}
  \mathtt{(}\underbrace{\textcolor{irname}{\mathtt{x}}}_{\textcolor{irname}{\mathrm{D}}}
  \;\underbrace{\textcolor{irplus}{\mathtt{+}}}_{\textcolor{irplus}{\mathrm{C}}}
  \;\underbrace{\textcolor{irleft}{\mathtt{1}}}_{\textcolor{irleft}{\mathrm{E}}}\mathtt{)}
  \textcolor{irset}{\mathtt{,}}\quad
  \underbrace{\textcolor{irright}{\mathtt{3}}}_{\textcolor{irright}{\mathrm{F}}}
  \textcolor{irset}{\mathtt{\}}}$};
\node[font=\large] at (10.55,-4.5)
  {$\text{IR type: }\underbrace{\textcolor{irtype}{\mathrm{Set(Int)}}}_{\textcolor{irtype}{\mathrm{A}}}$};
\end{tikzpicture}
\endgroup
   \caption{
    Decoding a byte array to produce a typed \tlaplus{} expression.  We assume
    that a scope contains only the integer variable~$x$.  In our encoding, sets
    have the default $\mathit{base} = 3$ number of enumerated expressions and
    maximum $\mathit{spread}=4$ from the base, so the above value \texttt{08}
    in B yields the number of element expressions: $2 =
    \mathit{base}+((8+\mathit{spread})\bmod
    (2\cdot\mathit{spread}+1))-\mathit{spread}$.
  }
  \label{fig:ir-decoding-example}
\end{figure}

Figure~\ref{fig:ir-decoding-example} shows an example of decoding the
expression $\{x + 1, 3\}$ from a byte array. One interesting aspect of this
encoding is choosing the number of elements in a set enumeration. In our early
design, we followed Hypothesis and read \emph{continuation markers} to decide,
whether to decode additional elements into a collection.  This did not work
well, as randomly-generated bytes were biased too much towards tiny data
structures. Instead, when working with sets and sequences, we decided to
introduce a \emph{base} collection size and a \emph{spread}. In this encoding,
an integer index is used to select a size within the interval~$[base - spread,
base + spread]$. (Technically, the size is also clamped, we omit this for
simplicity.)

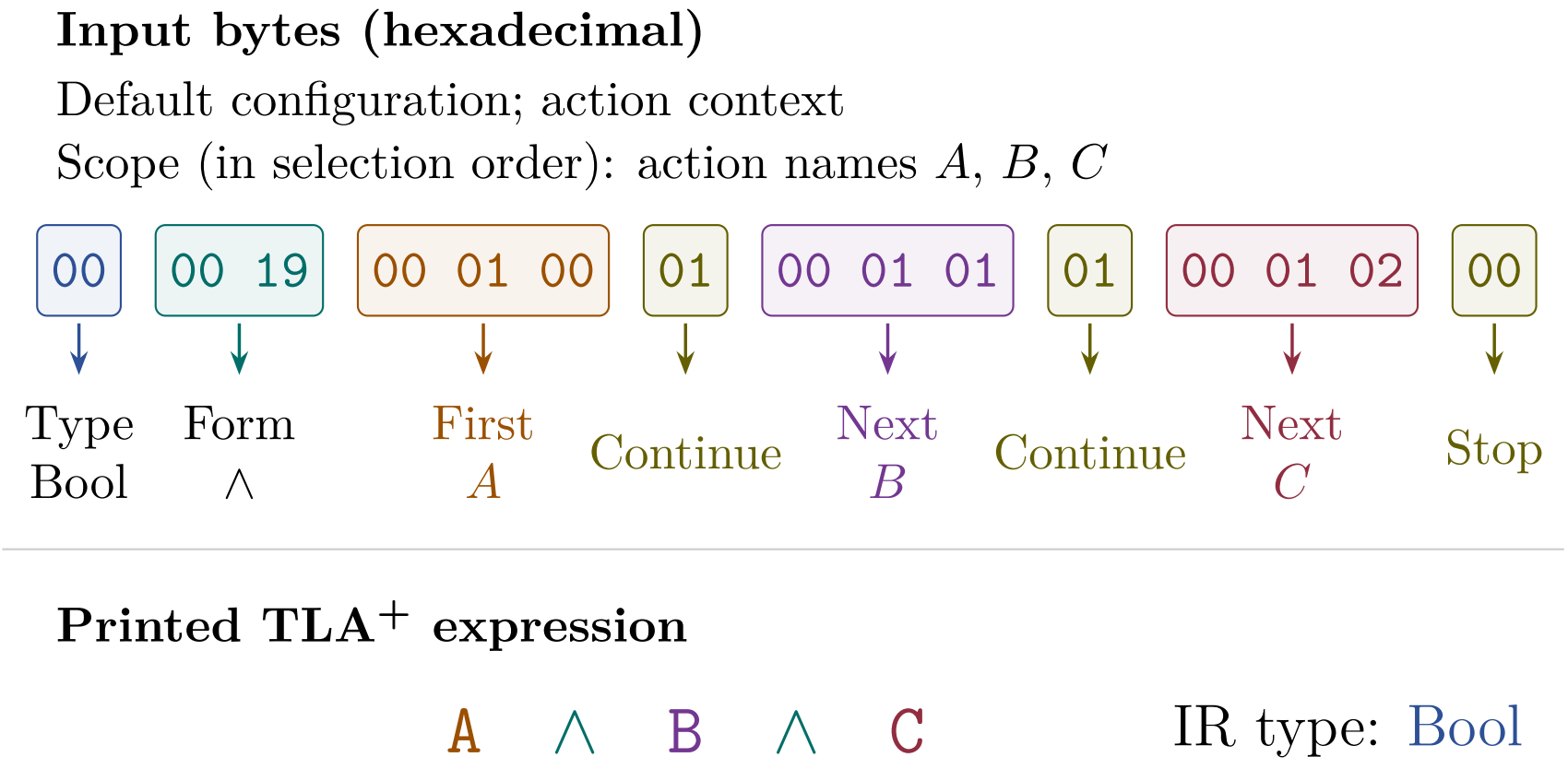
\begin{figure}
  \centering
\begingroup
\definecolor{contype}{RGB}{45,80,150}
\definecolor{conand}{RGB}{0,110,105}
\definecolor{confirst}{RGB}{155,80,0}
\definecolor{consecond}{RGB}{115,55,145}
\definecolor{conthird}{RGB}{145,45,65}
\definecolor{conmarker}{RGB}{100,95,0}
\begin{tikzpicture}[
  x=1cm,y=1cm,font=\small,
  byte/.style={minimum width=.6cm,minimum height=.65cm,inner sep=0pt,
    font=\ttfamily\normalsize},
  choice/.style={align=center,inner sep=0pt,font=\small},
  flow/.style={-{Stealth[length=1.7mm]},line width=.65pt}
]
\node[anchor=west,font=\small\bfseries] at (0,1.35) {Input bytes (hexadecimal)};
\node[anchor=west] at (0,.85) {Default configuration; action context};
\node[anchor=west] at (0,.4)
  {Scope (in selection order): action names $A$, $B$, $C$};

\foreach \start/\count/\shade in {
  0/1/contype,.85/2/conand,2.3/3/confirst,4.35/1/conmarker,
  5.2/3/consecond,7.25/1/conmarker,8.1/3/conthird,10.15/1/conmarker} {
  \draw[draw=\shade,fill=\shade!7,rounded corners=2pt]
    (\start,-.675) rectangle (\start+\count*.6,-.025);
}
\foreach \pos/\value/\shade in {
  .3/00/contype,1.15/00/conand,1.75/19/conand,
  2.6/00/confirst,3.2/01/confirst,3.8/00/confirst,
  4.65/01/conmarker,
  5.5/00/consecond,6.1/01/consecond,6.7/01/consecond,
  7.55/01/conmarker,
  8.4/00/conthird,9/01/conthird,9.6/02/conthird,
  10.45/00/conmarker}
  \node[byte,text=\shade] at (\pos,-.35) {\value};

\foreach \pos/\shade in {
  .3/contype,1.45/conand,3.2/confirst,4.65/conmarker,
  6.1/consecond,7.55/conmarker,9/conthird,10.45/conmarker}
  \draw[flow,draw=\shade] (\pos,-.73) -- (\pos,-1.1);
\node[choice,text width=1cm] at (.3,-1.65) {Type\\$\mathrm{Bool}$};
\node[choice,text width=1.25cm] at (1.45,-1.65) {Form\\$\land$};
\node[choice,text width=1.7cm,text=confirst] at (3.2,-1.65)
  {First\\$A$};
\node[choice,text width=1.5cm,text=conmarker] at (4.65,-1.65) {Continue};
\node[choice,text width=1.6cm,text=consecond] at (6.1,-1.65)
  {Next\\$B$};
\node[choice,text width=1.5cm,text=conmarker] at (7.55,-1.65) {Continue};
\node[choice,text width=1.6cm,text=conthird] at (9,-1.65)
  {Next\\$C$};
\node[choice,text width=1cm,text=conmarker] at (10.45,-1.65) {Stop};

\draw[black!20] (-.25,-2.35) -- (10.95,-2.35);
\node[anchor=west,font=\small\bfseries] at (0,-2.9)
  {Printed \tlaplus{} expression};
\node[font=\Large] at (4.65,-3.65) {
  $\textcolor{confirst}{\mathtt{A}}\quad
  \textcolor{conand}{\land}\quad
  \textcolor{consecond}{\mathtt{B}}\quad
  \textcolor{conand}{\land}\quad
  \textcolor{conthird}{\mathtt{C}}$};
\node[font=\large] at (9.4,-3.65)
  {$\text{IR type: }\textcolor{contype}{\mathrm{Bool}}$};
\end{tikzpicture}
\endgroup
   \caption{Decoding a conjunction: the first operand is mandatory;
    odd markers continue, even markers stop.}
  \label{fig:ir-continuation-example}
\end{figure}

Figure~\ref{fig:ir-continuation-example} shows an example of decoding~$A \land
B \land C$ from a byte array. When generating conjunctions and disjunctions, we
are using continuation markers.

To generate whole modules, we reuse the expression generators within a
specification skeleton, as illustrated by the example in
Section~\ref{sec:pipeline}. We first generate typed state variables and
auxiliary operator definitions. For each variable~$v$, \texttt{Init} contains a
constraint of the form $v = e$ or $v \in S$, where the expression generator
produces a value or set of the appropriate type. The invariant \texttt{Inv} is
a Boolean expression generated in the scope of the declared variables and
auxiliary operators. In addition to invariants, which are checked in every
reachable state, we can generate temporal properties over behaviors, together
with optional fairness conditions.

Generating \texttt{Next} requires additional structure: each generated action
assigns a next-state value to every variable it changes and explicitly leaves
the remaining variables unchanged. Expression generators supply the assignment
values and guards. We combine these actions by disjunction and add a step
counter to bound the number of non-stuttering transitions. Each major part of
the module receives a separate portion of the input bytes, so a large
expression in one part does not exhaust the bytes available to the others.

\section{Overview of the generation techniques}\label{sec:gen-techniques}

\subsection{PBT-like fuzzing with IR generators}\label{sec:pbt}

We have explained how IR generators work in Section~\ref{sec:ir-generators}.
The technique~\texttt{pbt} simply applies the IR generators to either produce a
single~\tlaplus{} expression, or a complete~\tlaplus{} module. The shape is
chosen with~\texttt{kind=["expr"|"module"]} in the config.

Even though we call this technique~PBT, we do not let the users specify the
properties as it is done in property-based testing. Our properties are fixed,
essentially, comparing the verdicts in the aggregator. However, we borrow the
idea of definining composable generators that use randomness to produce
tree-like data, which is a central concept in PBT frameworks.

For module generation, we divide the $N$ input bytes into separate sections
using the weights in Table~\ref{tab:module-section-weights}: each section gets
$\lfloor N\cdot w/W\rfloor$ bytes, where $w$ is its weight and $W$ is the sum
of enabled weights (19 with temporal generation, 16 without), and the last
enabled section receives the rounding remainder.

\begin{table}
  \centering
  \caption{Input-byte weights for generated module sections, in decoding order down each column pair.
    The temporal property section is omitted when temporal generation is disabled.}
  \label{tab:module-section-weights}
  \begin{tabular}{lr@{\hspace{2em}}lr}
    \toprule
    \tablehead{Section} & \tablehead{Weight} & \tablehead{Section} & \tablehead{Weight} \\
    \midrule
    Variables & 1 & Initial predicate (\texttt{Init}) & 2 \\
    Auxiliary operators & 2 & Next-state relation (\texttt{Next}) & 5 \\
    Invariant (\texttt{Inv}) & 3 & Temporal property and fairness & 3 \\
    Action operators & 3 & & \\
    \bottomrule
  \end{tabular}
\end{table}

To skip low-quality inputs, we additionally filter out the generated
expressions and modules by using the following criteria:

\begin{enumerate}

  \item \textbf{Duplicates.} Entries with identical hashes over their inputs
    are considered duplicates. Only the first such an entry is admitted, and
    the rest are rejected. In a campaign of 100,000 entries, the number of
    duplicates reaches 1--2\%, so this simple rule filters out fruitless
    computations.

  \item \textbf{Rejected entries.} A small number of entries are simply
    rejected by the generator, e.g., an anonymous operator definition is not a
    value in~\tlaplus{}, so it can only be used as a parameter of another
    operator.

  \item \textbf{Low richness entries.} We compute a \emph{richness score} for
    the nested data structures: sets, sequences, tuples, and
    records. Roughly, at each level of nesting~$\ell$, an expression
    constructing a data structure of~$n$ elements receives the score of~$n
    \cdot 2^\ell$, and the scores are summed up recursively. Further, we
    randomly choose a cohort~$c \in [0, 10)$, to which a currently generated
    expression~$e$ belongs to. The cohort requires the richness score to be at
    least~$\lceil 1.5^{c-1}\rceil$ for $c > 0$, while cohort~0 has threshold~0.
    This way, we still can generate empty data
    structures, but avoid generating them all the time.

  \item \textbf{Known defects.} When running multiple campaigns, we often want
    to avoid the inputs that lead to the defects that were discovered earlier.
    Hence, the user may supply their signature database
    with~\texttt{known\_defects}. The IR expressions that match the known
    defects are rejected immediately. Once a defect has been fixed, we
    reclassify it as \emph{closed}, and the inputs matching its pattern are
    considered regression tests --- they are not rejected anymore.

\end{enumerate}

\paragraph{Support for user-defined operators.} The Apalache team dropped
support for recursive operators and functions in favor of the obviously
terminating operators such as~\texttt{FoldSet} and~\texttt{FoldSeq} some time
ago. Hence, we cannot do differential testing~\texttt{RECURSIVE} operators and
recursive operators with Apalache directly.

Instead, we let the users write their custom operator definitions for TLC and
Apalache in a custom library. The library under~\texttt{libraries/recursive}
contains the definitions for testing recursive operators. For example, the
module~\texttt{RecursionApalache.tla} defines the
operator~$\mathit{SetCount}(S)$ simply as~$\mathit{Cardinality(S)}$, whereas
the module~\texttt{RecursionTLC.tla} defines it as follows:

\begin{lstlisting}[style=tlaplus]
    RECURSIVE SetCount(_)
    SetCount(S) == IF S = {} THEN 0 ELSE 1 + SetCount(S \ {Any(S)})
\end{lstlisting}

We apply a similar approach to testing the~\tlaplus{} community modules. The
community modules require special handling in the fuzzer, as they are
overridden by the model checkers: Apalache rewires the definitions with custom
operators that are defined directly in~\tlaplus{}, and TLC applies Java
overrides. FuzzTLA found several issues in the Java overrides.

\subsection{Mutations}\label{sec:mutations}

On top of~\texttt{pbt}, we have also implemented mutations. We have decided to
mutate only high-quality inputs, as mutating unproductive inputs would waste
relatively expensive checker runs. Hence, the mutator receives inputs from
the quality gate, which ranks eligible entries lexicographically by the
following metrics, preferring larger values in the order listed:

\begin{enumerate}
  \item \textbf{Projected depth:} the depth of exploration. The changes
    that only change fuzzer's internal variables are ignored.

  \item \textbf{Projected states:} the number of distinct states after the
    same projection (log).

  \item \textbf{Temporal shapes:} the number of distinct temporal shapes in the
    property, e.g., whether~$\square$ or~$\Diamond$ appear in the property
    (log).

  \item \textbf{Discovering actions:} the number of actions that discover a new
    state.

  \item \textbf{State-value size:} the maximum number of literals and
    constructors in a concrete state among the visited states (log).

  \item \textbf{Collection size/cardinality:} the maximum size of a
    collection in a concrete state among the visited states (log).

  \item \textbf{Value nesting:} the maximum nesting depth of values
    in a concrete state among the visited states.
\end{enumerate}

Several metrics above are labelled with~(log), which stands for
\emph{logarithmic bucket}, which are computed as $b(v) =
\lfloor\log_2(v+1)\rfloor$ for a concrete value~$v$.  By using logarithmic
buckets, we compare entries on their essential metric, so an otherwise
low-quality does not win over a better entry e.g. by having one more distinct
state. The exploration metrics are collected by querying TLC via its public
API; temporal shapes are computed by inspecting the property's intermediate
representation.

The mutator randomly applies mutations from
Table~\ref{tab:mutation-weights} to the binary input of an entry. Each mutant
receives one edit, followed by additional edits while successive coin flips
permit, up to the configured limit~\texttt{max\_edits}, which defaults to~1.

\begin{table}
  \centering
  \caption{Byte-level mutations and their default selection weights.}
  \label{tab:mutation-weights}
  \begin{tabular}{lrp{0.57\textwidth}}
    \toprule
    \tablehead{Mutation} & \tablehead{Weight} & \tablehead{Effect} \\
    \midrule
    \texttt{random\_byte} & 8 & Replace one byte with a random byte. \\
    \texttt{bitflip} & 8 & Flip one randomly selected bit. \\
    \texttt{parity\_flip} & 8 & Flip the lowest bit of one byte, toggling a
      continuation marker when the byte encodes one. \\
    \texttt{copy} & 4 & Copy up to 32 bytes over another position,
      preserving input length. \\
    \texttt{duplicate} & 1 & Insert a copy of a block of up to 32 bytes
      immediately after that block. \\
    \texttt{insert} & 1 & Insert up to 8 random bytes. \\
    \texttt{erase} & 1 & Delete up to 16 bytes. \\
    \texttt{splice} & 1 & Combine a prefix of the parent with a suffix of
      another selected parent, cut at independent offsets. \\
    \bottomrule
  \end{tabular}
\end{table}

To periodically produce mutations, we divide a campaign into generations. The
number of produced entries per generation is set in the configuration file,
defaulting to~1000. Each generation mixes PBT-generated entries with mutants,
accoding to the configured ratio.

\subsection{Metamorphic testing}\label{sec:metamorphic}

The PBT technique is using one model checker as an oracle for the other one.
This requires the both model checkers to be compatible in their feature set.
While TLC has good support for temporal operators, Apalache has only an
experimental prototype for temporal operators. Hence, differential testing of
temporal operators with the TLC-Apalache pair is incomplete.

Metamorphic testing~\cite{ChenCheungYiu1998,SeguraEtAl2016} is an approach that
does not need an oracle. Instead, the system is tested against itself, by
applying equivalent transformations. The simplest example of such an equivalent
transformation is rewriting~$x + y$ into~$y + x$, which uses commutativity of
mathematical integers. If the transformed system behaves differently from the
original one, we know that there is a bug.

We distinguish between testing of two kinds of transformations:

\begin{enumerate}
  \item Transforming the system specification $\mathit{Init}\,\land\,
    \square[\mathit{Next}]_{\mathit{vars}}\,\land\,\square\mathit{Inv}$
    into an equivalent formula $\mathit{Init}_C\,\land\,
    \square[\mathit{Next}_C]_{\mathit{vars}}\,\land\,\square\mathit{Inv}_C$.

  \item Transforming a temporal property~$\varphi$ into an equivalent property~$\psi$,
    e.g., $\Diamond P$ into~$\Diamond\Diamond P$.

\end{enumerate}

\paragraph{Transforming specifications.} We apply transformations to~\tlaplus{}
expressions to construct predicate~$\mathit{Init}_C$ from~$\mathit{Init}$,
action $\mathit{Next}_C$ from~$\mathit{Next}$, and invariant~$\mathit{Inv}_C$
from ~$\mathit{Inv}$. Additionally, we introduce an auxilliary
variable~\texttt{step} that counts the number of taken steps. This variable is
used to construct the invariant:

\begin{equation*}\label{eq:tinv}
  \mathit{TInv} \triangleq (\mathit{step} = 0 \Rightarrow
    \mathit{Init}_C)\,\land\,(\mathit{Inv} \Leftrightarrow \mathit{Inv}_C)
\end{equation*}

Depending on the model checker, we check slightly different combinations of
invariants against~$\mathit{Init}\,\land\, \square[\mathit{Next}]_{\mathit{vars}}$:

\begin{itemize}
  \item TLC checks the properties~$\square[\mathit{Next}_C]_{\mathit{vars}}$
    and~$\square\mathit{TInv}$.

  \item Apalache checks the state invariant~$\mathit{TInv}$ and the action
    invariant~$\mathit{Next}_C$.

\end{itemize}

If any of the above invariants fails, we know that the corresponding model
checker treated an equivalent transformation incorrectly and report a
violation.

Instead of hard-coding metamorphic transformations, FuzzTLA reads the
transformations from a~\tlaplus{} file. The standard transformations are
written in~\texttt{Rewrites.tla} under~\texttt{libraries/rewrites}.  There, we
collect known equivalences, including equivalences over Booleans, integers,
sets, sequences, etc. Since our intermediate representation is typed, it easy
to filter out the equivalences that do not match the expected type. Below
is an example of such an equivalence:

\begin{lstlisting}[style=tlaplus]
  \* @type: (a -> b, a, b) => Bool;
  \* @weight: 8;
  ExceptAsCtor(f, x, y) ==
    [f EXCEPT ![x] = y] = [e \in DOMAIN f |-> IF e = x THEN y ELSE f[e]]
\end{lstlisting}

Moreover, we do not have to blindly accept validity of those equivalences. They
are proven with~TLAPS in~\texttt{RewritesProofs.tla}. Below is the proof
for~\texttt{ExceptAsCtor}:

\begin{lstlisting}[style=tlaplus]
  THEOREM ExceptAsCtorValid ==
  ASSUME NEW D, NEW R, NEW f \in [D -> R], NEW x, NEW y PROVE ExceptAsCtor(f, x, y)
  BY DEF ExceptAsCtor
\end{lstlisting}

\paragraph{Transforming temporal properties.} As for temporal properties, we
simply check that they are either both violated, or none of them is violated.
They are written in the module~\texttt{TemporalRewrites.tla}. Below are several
equivalences from this module, whose validity is also proven with TLAPS:

\begin{lstlisting}[style=tlaplus]
    AlwaysAsNotEventually(F) == []F <=> ~<>~F

    EventuallyUnfold(F) == <>F <=> (F \/ <>F)

    EventuallyAndIdem(F) == <>F <=> (<>F /\ <>F)
\end{lstlisting}

\subsection{Graph-based testing}\label{sec:gbt}

The techniques of Sections~\ref{sec:pbt}--\ref{sec:metamorphic} generate
expressions at random. These techniques compute various metrics and select
mutations to improve the quality of the state exploration. However, there is no
guarantee that these techniques produce rich enough transition systems, so we
can detect issues in the model checkers that are caused by long executions or
particular shapes of cycles.

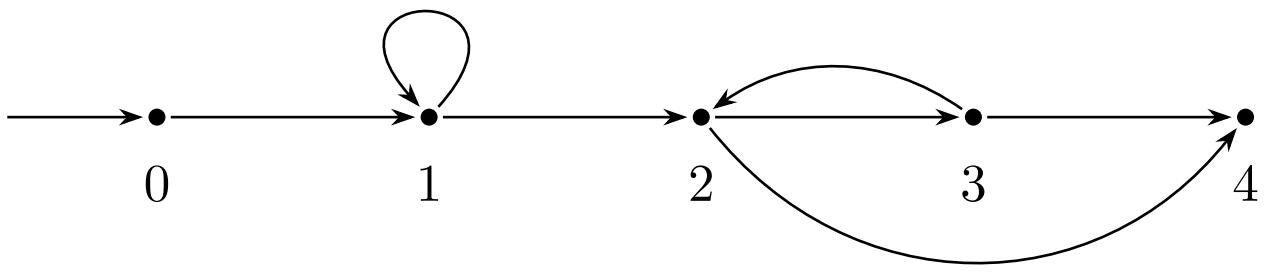
\begin{figure}
  \centering
\begin{tikzpicture}[
  x=1.8cm,y=1cm,
  vertex/.style={circle,fill=black,inner sep=0pt,minimum size=3.2pt,
    outer sep=1pt},
  edge/.style={-{Stealth[length=1.6mm,width=1.1mm]},line width=.5pt},
  every label/.style={font=\small,label distance=3pt}
]
\foreach \i in {0,...,4}
  \node[vertex,label=below:{$\i$}] (v\i) at (\i,0) {};

\draw[edge] (-.55,0) -- (v0);
\foreach \u/\v in {0/1,1/2,2/3,3/4}
  \draw[edge] (v\u) -- (v\v);
\draw[edge] (v1) .. controls (1.45,.9) and (.55,.9) .. (v1);
\draw[edge] (v3) to[out=145,in=35] (v2);
\draw[edge] (v2) .. controls (2.55,-1.25) and (3.45,-1.25) .. (v4);
\end{tikzpicture}
   \caption{A graph used to generate a specification. Initially, $pc = 0$.
    Each edge $u \to v$ executes the generated data assignments
    $\mathit{Node}_u$ and updates $pc$ from $u$ to $v$.
    A step counter bounds the number of transitions along edges.
    For the invariant $pc \ne 4$, the shortest counterexample has three
    transitions ($0 \to 1 \to 2 \to 4$); with a bound of two, the invariant holds.}
  \label{fig:graph-based-testing}
\end{figure}

In our discussions, Dmitry Kulagin proposed to turn the question around: What
if we produce a random graph, and, knowing its structure, test that the model
checkers find the expected properties of the graph? For example, looking at the
graph in Figure~\ref{fig:graph-based-testing}, we know that node~4 is reachable
from node~0 in four steps. This gives us an external oracle, which does not
depend on the implementations of the model checkers under test.

The technique~\texttt{gbt} implements this idea for \emph{state reachability}.
Like the other techniques, it works over an input byte array. The graph
structure is generated from the input. Additionally, this technique uses IR
generators to produce assignments and guards over a few variables. All guards
are valid~\tlaplus{} equivalences that we borrow from the library of
metamorphic transformations, see Section~\ref{sec:metamorphic}. Hence, we know
that those guards cannot change the graph reachability by construction. The
generator introduces two auxilliary variables~\texttt{pc} and~\texttt{step} to
directly encode the graph structure in~$\mathit{Init}$ and~$\mathit{Next}$.

We illustrate this technique by simply giving an example of a~\tlaplus{}
specification that can be be produced by~\texttt{gbt} for the graph
in Figure~\ref{fig:graph-based-testing}:

\begin{lstlisting}[style=tlaplus]
---- MODULE GraphExample ----
EXTENDS Integers
VARIABLES var0, var1, pc, step
vars == <<var0, var1, pc, step>>

Node0 == var0' = var0 + 1 /\ UNCHANGED var1
Node1 == var1' = var1 \cup {var0} /\ UNCHANGED var0
Node2 == var0' = var0 + 1 /\ var1' = var1 \cup {var0}
Node3 == var1' = var1 \ {var0} /\ UNCHANGED var0
Node4 == var0' = 0 /\ UNCHANGED var1

Init == var0 = 0 /\ var1 = {} /\ pc = 0 /\ step = 0

Next ==
  \/ step < 3 /\ pc = 0 /\ Node0 /\ pc' = 1 /\ step' = step + 1
  \/ step < 3 /\ pc = 1 /\ Node1 /\ pc' = 2 /\ step' = step + 1
  \/ step < 3 /\ pc = 1 /\ Node1 /\ pc' = 1 /\ step' = step + 1
  \/ step < 3 /\ pc = 2 /\ Node2 /\ pc' = 3 /\ step' = step + 1
  \/ step < 3 /\ pc = 2 /\ Node2 /\ pc' = 4 /\ step' = step + 1
  \/ step < 3 /\ pc = 3 /\ Node3 /\ pc' = 4 /\ step' = step + 1
  \/ step < 3 /\ pc = 3 /\ Node3 /\ pc' = 2 /\ step' = step + 1
  \/ UNCHANGED vars

Inv == pc /= 4

Spec == Init /\ [][Next]_vars
====
\end{lstlisting}

In our opinion, this technique has even a greater potential for testing
\emph{temporal properties} against a finite graph. However, implementing an
external oracle of this kind would, essentially, require us to implement (or
re-use) a yet another model checker over relatively small Kripke structures.
This is an interesting project on its own, but it is out of scope for the
current version of~FuzzTLA.

\section{Experiments}\label{sec:experiments}

Over the course of this project, we ran over 90 fuzzing campaigns against TLC
and Apalache, and a few against Manyan. In the course of those campaigns,
FuzzTLA generated and tried about 20 million of~\tlaplus{} specifications. The
experiments were run on a dedicated machine equipped with AMD Ryzen 9 5950X
16-Core Processor and 128~GB memory. Due to availability of many CPU cores and
large memory capacity, multiple corpus entries were checked in parallel. Since
we were running fuzzing campaigns while developing the tool, most of the corpus
entries are not reproducible with the latest version of FuzzTLA, but they are
reproducible with the versions that are compiled against a given commit.

Table~\ref{tab:findings} summarizes all issues that were found across the
campaigns. Since manually triaging thousands of failures would be infeasible,
we ran several generations of Claude Code Opus and Codex GPT to triage the
findings. At some point Codex refused to reproduce our findings against TLC and
Apalache. Hence, we switched to Kimi K3 to be able to continue the project. To
reduce the token usage, we introduced a script~\texttt{triager.py} that
automatically filters out the known findings and labels only the previously
unknown ones as new. The AI tools have to update this script, whenever they
file a new finding or close a fixed one.

To evaluate the detection abilities of the latest version of FuzzTLA, we ran
several campaigns against the version of TLC from February 2026 (commit
hash~\texttt{7e64fd0}). In this experiment, we focused on reproducing findings
in TLC. All four campaigns used one TLC worker and did not quarantine the known
defects. The first three campaigns used Apalache~0.63.0 as an oracle.
Metamorphic testing used TLC itself as an oracle.
Table~\ref{tab:campaign-findings} separates findings already known to us from
newly diagnosed issues, distinguishing historical issues already fixed upstream
from those still present in the latest TLC tested during triage. The latter was
\texttt{bc1b506} for corpora~87 and~88, \texttt{1138302} for corpus~91, and
\texttt{40a7882} for corpus~93.

\begin{table}[t]
  \centering
  \caption{Findings in the campaigns against TLC \texttt{7e64fd0} (Feb. 2026).
  As ``known'', we count TLC and SANY findings from Table~\ref{tab:findings}.
  The ``new'' columns count issues newly
  diagnosed by the specific campaign: already fixed in, or still reproducing on,
  the latest TLC tested. The cumulative row sums the input counts and counts
  each issue once, using the
  catalog known before campaign~87 as its baseline; issues discovered during
  these experiments remain in the ``new'' columns.
  \emph{Wall} is the wall-clock time of the campaign;
  \emph{Total} is the time summed over all parallel jobs (input generation,
  parsing, TLC, Apalache, aggregation, and quality checks).
  Both are in hours.}
  \label{tab:campaign-findings}
  \small
  \setlength{\tabcolsep}{4pt}
  \begin{tabular}{@{}rlrrrrrrr@{}}
    \toprule
    & & & \multicolumn{2}{c}{\tablehead{Known}}
      & \multicolumn{2}{c}{\tablehead{New}}
      & \multicolumn{2}{c}{\tablehead{Time (h)}} \\
    \cmidrule(lr){4-5} \cmidrule(lr){6-7} \cmidrule(lr){8-9}
    \tablehead{Campaign} & \tablehead{Technique} & \tablehead{Inputs}
      & \tablehead{Found} & \tablehead{Missed}
      & \tablehead{Fixed} & \tablehead{Persisting}
      & \tablehead{Wall} & \tablehead{Total} \\
    \midrule
    87 & PBT                 & 500K & 13/26 & 13 & 3 & 1 & 93.7 & 1,695 \\
    88 & Metamorphic         & 250K & 10/27 & 17 & 1 & 1 & 75.3 & 1,524 \\
    91 & PBT + mutations     & 200K & 12/29 & 17 & 1 & 0 & 16.4 &   344 \\
    93 & Metamorphic + mutations & 200K & 12/29 & 17 & 3 & 1 & 55.5 & 255 \\
    \midrule
    \multicolumn{2}{l}{\textbf{Cumulative}}
      & \textbf{1.15M} & \textbf{14/26} & \textbf{12} & \textbf{8} & \textbf{3}
      & \textbf{240.9} & \textbf{3,817} \\
    \bottomrule
  \end{tabular}
\end{table}

\paragraph{Property-based testing.} Campaign~87 produced 500,000~\tlaplus{}
specifications and identified 13 of the 26 known TLC-side findings, including
two since-fixed verdict defects.  The old version of TLC also rejected the
following forms of temporal properties: a Boolean state variable, an operator
argument, and a \textsc{let} around an action property.  All three had already
been fixed upstream. One newly discovered SANY parsing defect,
\texttt{sany-004}, remained in the latest TLC and in Apalache's bundled
parser.\footnote{\href{https://github.com/tlaplus/model-checker-hardening/blob/main/docs/reports/corpus87-pbt-clean-tlc-feb2026.md}{Corpus87
report}. Triage: FuzzTLA \texttt{a410726a}.}

\paragraph{Mutation testing.} Campaign~91 produced 200,000 inputs with the
recursion library; 74.6\% were mutants with up to five byte edits. It
identified 12 known findings. Only mutants triggered the 48 instances of
\texttt{tlc-014}, whose parents had passed differential testing. The campaign
also exposed a previously unknown historical defect: expanding a recursive
Boolean operator during liveness translation never reached its base case.
Of its 191 instances, 148 were mutants. This defect had already been fixed
upstream, and the campaign added no previously unknown issue in the latest
TLC.\footnote{\href{https://github.com/tlaplus/model-checker-hardening/blob/main/docs/reports/corpus91-mut-clean-tlc-feb2026.md}{Corpus91 report}.
Triage: FuzzTLA \texttt{f185e6a1}.}

\paragraph{Metamorphic testing.} Campaign~88 adopted inputs from campaign~87
and added temporal rewrites. All 5,589 TLC metamorphic violations came from two
known verdict defects. It also exposed a historical rejection of
negated action formulas and the still-present performance defect
\texttt{tlc-performance-003}: 229 timeouts occurred during tableau
construction.\footnote{\href{https://github.com/tlaplus/model-checker-hardening/blob/main/docs/reports/corpus88-pbt-clean-tlc-feb2026.md}{Corpus88
report}.  Triage: FuzzTLA \texttt{fa5b6c03}.}

Campaign~93 combined fresh rewrites of campaign~91 inputs with mutation,
producing 200,000~\tlaplus{} specifications and 5,253 metamorphic violations.
It newly diagnosed three historical issues already fixed upstream: two involved
translation of \texttt{IF} branches and one produced finite counterexamples to
valid temporal properties. At least five mutants exposed a new crash on a valid
temporal property: Liveness translation eagerly evaluated a constant operand
that ordinary evaluation never reached
(\texttt{tlc-025}).\footnote{\href{https://github.com/tlaplus/model-checker-hardening/blob/main/docs/reports/corpus93-mt-clean-tlc-feb2026.md}{Corpus93
report}.  Triage: FuzzTLA \texttt{1397e7b5}.}

\paragraph{Bottom line.} Together, the four campaigns missed 12 of the 26
TLC/SANY findings known to us before campaign~87. Three were outside their
configurations: \texttt{tlc-020} requires multiple TLC workers,
\texttt{sany-003} was introduced after the tested TLC version, and
\texttt{sany-002} requires a label inside an \textsc{except} clause, which the
generator does not produce. Two findings, \texttt{tlc-011} and
\texttt{tlc-023}, could not be separated from other temporal-formula failures.
The remaining seven have not been found in the four campaigns, though the
campaign configurations potentially enabled them: \texttt{tlc-004},
\texttt{tlc-005}, \texttt{tlc-006}, \texttt{tlc-007}, \texttt{tlc-021},
\texttt{tlc-022}, and \texttt{sany-001}.

\section{Selected findings}\label{sec:selected-findings}

We selected five issues that were caused by concurrency, temporal reasoning,
and symbolic encodings. The linked findings contain the reproductions and the
corresponding tool revisions.

\paragraph{Race condition in TLC.} In 25 runs of one campaign, TLC reported
different numbers of distinct states for single-worker and multi-worker runs,
whereas the verdicts matched. In those cases, workers normalized a shared set
by sorting its elements in place, allowing concurrent updates to lose or
duplicate elements. A reduced specification produced impossible values such as
the printed set \textsc{\{false, false\}} and spurious invariant violations.
This campaign independently reproduced the issue that was submitted several
weeks before that.\footnote{ Issue
\href{https://github.com/tlaplus/tlaplus/issues/1445}{tlaplus-1445}.  }
\footnote{\href{https://github.com/tlaplus/model-checker-hardening/blob/main/findings/TLC/tlc-020.md}{Finding
tlc-020}.  FuzzTLA \texttt{4206d99}; TLC \texttt{d2e1472}.}

\paragraph{Spurious temporal counterexamples in TLC.} TLC rejected valid
temporal properties when a double negation surrounded a temporal subformula
beneath another temporal operator, e.g., $\square(\neg(\neg(\square(x >=
0))))$. TLC reported a one-state counterexample with $x = 0$, whereas the
equivalent property $\square\square(x \geq 0)$ passed.
\footnote{\href{https://github.com/tlaplus/model-checker-hardening/blob/main/findings/TLC/tlc-014.md}{Finding
tlc-014}.  FuzzTLA \texttt{ef6df80}; TLC \texttt{142d0ba}; Apalache
\texttt{f0dec98}.}

\paragraph{Incorrect temporal encodings in Apalache.} Metamorphic testing
exposed wrong verdicts for conjunctions containing ``eventually''.  Apalache
reported a counterexample to the valid property $\square((x \land \Diamond x)
\Rightarrow x)$. It also missed a lasso of length~3 for the property $(x \land
\Diamond \neg x) \leadsto \square x$, while TLC found one.
\footnote{\href{https://github.com/tlaplus/model-checker-hardening/blob/main/findings/apalache-temporal/apalache-temporal-006.md}{Finding
apalache-temporal-006}.  FuzzTLA \texttt{4feb6f8e}; TLC \texttt{309e489};
Apalache \texttt{3eb15b2}.}

\paragraph{Function sets with empty domains or co-domains.} The function set
$[\{\} \to T]$ contains exactly the empty function, whereas $[S \to \{\}]$ is
empty when $S$ is non-empty. These edge cases exposed distinct defects in both
checkers. TLC compared domains and co-domains pairwise, so it considered such
function sets to be unequal, even though their fingerprints agreed. Apalache
considered $[\{\} \to \{\}]$ as empty, which eliminating some initial states
and produced false negatives. Interestingly, in this case we needed the third
tool to serve as an oracle
(TLAPS).\footnote{\href{https://github.com/tlaplus/model-checker-hardening/blob/main/findings/TLC/tlc-022.md}{Finding
tlc-022}: FuzzTLA \texttt{4bbaf66c}, TLC \texttt{b123b22} (affected), and
Apalache \texttt{3eb15b2} (comparison).
\href{https://github.com/tlaplus/model-checker-hardening/blob/main/findings/apalache-bmc/apalache-bmc-002.md}{Finding
apalache-bmc-002} and
\href{https://github.com/tlaplus/model-checker-hardening/blob/main/findings/apalache-bmc/apalache-bmc-017.md}{finding
apalache-bmc-017}: Apalache \texttt{f0dec98} (affected); fixes verified with
FuzzTLA \texttt{b7caaf2}, TLC \texttt{341472c}, and Apalache \texttt{3eb15b2}.}

\paragraph{A false invariant accepted by Apalache.} Apalache accepted the
invariant $\textsc{false}\,\land\,L = 0$ when the operator $L$ contained a
\textsc{case} without \textsc{other} and its guard used \textsc{enabled}. The
tool generated two verification conditions, including \textsc{false}, yet
returned \texttt{NoError}.  Adding an \textsc{other} arm caused the unsupported
\textsc{enabled} expression to be
diagnosed.\footnote{\href{https://github.com/tlaplus/model-checker-hardening/blob/main/findings/apalache-bmc/apalache-bmc-019.md}{Finding
apalache-bmc-019}.  Corpus reproduction: FuzzTLA \texttt{41bda26}; TLC
\texttt{957faa0}; Apalache \texttt{f0dec98}.}

\section{Tool limitations}

The current implementation of FuzzTLA has several limitations:

\begin{itemize}

  \item Since FuzzTLA uses Apalache IR, it inherits its limitations. In
    particular, it works with a single flattened module. Hence, we cannot test
    instances and refinement without extending the IR.

  \item Apalache has experimental support of temporal properties, especially,
    of~\textsc{enabled} and fairness. To achieve feature parity with TLC, we
    have to fix this.

\end{itemize}

In addition to that, graph-based testing only checks state reachability, see
Section~\ref{sec:gbt}.  We believe that it has great potential for finding
issues with temporal properties.

\section{Conclusions}

This project exceeded our own expectations. FuzzTLA found issues in the
battle-tested and peer-reviewed TLC and the SANY parser. Moreover, the fuzzer
uncovered several issues in preprocessing phases and SMT encodings of Apalache,
where we expected them the least. On positive, we do not consider any of the
issues to be critical. Most of them resulted in false positives. Missing
behaviors due to the incorrect encoding of~$[\{\} \rightarrow \{\}]$ in
Apalache is probably the closest to being a critical issue from the correctness
perspective.

Comparing with the classical fuzzers like AFL and CargoFuzz, our fuzzer has to
account for relatively slow runs of TLC and Apalache. Hence, \emph{the model
checkers become a bottleneck}. As a result, we cannot quickly propagate
mutations through the fuzz inputs. We compensate for this by introducing
techniques that exploit the problem structure. Instead of bombarding the tools
with completely random inputs, we feed them the inputs that have a good chance
of passing the parser. Moreover, we apply more sophisticated techniques such as
metamorphic testing and graph-based testing.

A potential follow-up to this project is to transfer some of the fuzzing
techniques to testing TLAPS. For example, metamorphic testing could explore
whether preprocessing steps in the proof system could produce unexpected
results.

Finally, we could move fast in this projects, thanks to using the AI tools.  It
would be much harder to triage thousands of aggregation failures. The frontier
models are quite good and finding the root cause, grouping different inputs by
the root cause, writing findings. On negative, the AI tools favor code
duplication to code refactoring. To keep the code in control, we did several
waves of refactoring with the AI tools, directing them at the most glaring
architectural and coding issues.

\section*{Acknowledgments}

This research was supported by a grant from the \tlaplus{} Foundation.  The
author thanks Dmitry Kulagin, Markus Kuppe, Stephan Merz, and Chris Newcombe
for discussions about the project structure and the technical decisions in the
framework, as well as feedback on the tool. Special thanks to Markus Kuppe and
Ju Lin for fixing multiple bugs that we found with FuzzTLA.

\bibliographystyle{plainnat}

\end{document}